\pdfoutput=1 % arXiv: build with pdflatex (PDF figures). Keep within the first 5 lines.
\documentclass[runningheads,orivec]{llncs} %

\usepackage[T1]{fontenc}
\usepackage{amsmath}
\usepackage{amssymb}
\usepackage{graphicx}
\usepackage{tikz}
\usetikzlibrary{arrows.meta,positioning}
\definecolor{paperblue}{HTML}{0B3C8C}
\definecolor{paperorange}{HTML}{F28E2B}
\newcommand{\glyphHL}{\textcolor{paperblue}{$\bullet$}}
\newcommand{\glyphPR}{\textcolor{paperorange}{\rule{0.9ex}{0.9ex}}}
\usepackage{booktabs}
\usepackage{multirow}
\usepackage{threeparttable}
\usepackage{xurl} %
\usepackage[hidelinks]{hyperref}
\usepackage[capitalize]{cleveref}
\usepackage[expansion=false]{microtype} %

\newcommand{\biteDeepN}{1249}         %
\newcommand{\biteDeepNS}{1053}        %
\newcommand{\biteDeepRef}{895}       %

\newcommand{\rerankWide}{0.650}
\newcommand{\ceFullWide}{0.635}

\newcommand{\denseWide}{0.590}

\newcommand{\driftCeil}{0.32}

\newcommand{\battN}{344}

\newcommand{\battNperm}{10^5}

\newcommand{\ppLo}{127}
\newcommand{\ppHi}{5.3}

\newcommand{\gbWide}{469}

\newcommand{\bufferB}{0.003}

\newcommand{\parityQwen}{0.955}

\newcommand{\rerankPerQuery}{7.1}

\newcommand{\tsEightBin}{0.008}  %

\newcommand{\cnbBin}{0.016}

\newcommand{\slidesPages}{4{,}243}
\newcommand{\slidesDecks}{126}
\newcommand{\slidesQueries}{2{,}406}

\newcommand{\parTsHeadNdcg}{0.627}

\newcommand{\parCnFullNdcg}{0.611}

\newcommand{\tailCeHurt}{23}
\newcommand{\tailCeMean}{0.07}

\newcommand{\cbBinLo}{0.003}
\newcommand{\cbBinHi}{0.007}

\newcommand{\langWorst}{0.0022}

\newcommand{\preCmvbPar}{0.038}
\newcommand{\preCmvbPre}{$-0.008$}
\newcommand{\preCpPar}{0.018}
\newcommand{\preCpPre}{$-0.004$}
\newcommand{\preCsPar}{0.025}
\newcommand{\preCsPre}{0.004}

\newcommand{\preQualHi}{107}

\newcommand{\preCnPar}{0.011}
\newcommand{\preCnPre}{$-0.002$}
\newcommand{\preCnQual}{102.5}

\newcommand{\resqRatio}{3.85}
\newcommand{\resqOneRatio}{7.4}

\newcommand{\resqNarrowN}{five}

\newcommand{\headlessCmvbGain}{0.036}
\newcommand{\headlessCsGain}{0.014}
\newcommand{\headlessCsPct}{94}
\newcommand{\headlessCpGain}{0.018}

\newcommand{\pcaBinKilo}{0.002}
\newcommand{\pcaBinHalfKilo}{0.003}

\newcommand{\latNineteenK}{48}

\newcommand{\rpBinOneTwoEight}{0.26}
\newcommand{\rpBinThreeTwenty}{0.08}
\newcommand{\pcaBinOneTwoEight}{0.015}
\newcommand{\pcaBinThreeTwenty}{0.006}

\newcommand{\eTwoCpPca}{0.004}
\newcommand{\eTwoCpHead}{0.019}
\newcommand{\eTwoCmvbPca}{0.022}
\newcommand{\eTwoCmvbHead}{0.038}
\newcommand{\eOneLo}{0.005}
\newcommand{\eOneHi}{0.006}
\newcommand{\eOneTomLo}{0.007}
\newcommand{\eOneTomHi}{0.008}

\newcommand{\suppref}[1]{\ifsupp\cref{#1}\else the artifact\fi}

\newcommand{\bypCnBinNdcg}{0.628}
\newcommand{\bypCnByteRatio}{3.5}

\newcommand{\probeWideMax}{0.0043}
\newcommand{\fillTsEightMM}{0.0125}
\newcommand{\fillTsEightMMBound}{0.0232}
\newcommand{\fillTsFourMM}{0.0143}
\newcommand{\fillTsFourMMBound}{0.0241}
\newcommand{\fillCnbMM}{0.0241}
\newcommand{\fillCnbMMBound}{0.0372}
\newcommand{\fillMMLo}{0.012}   %

\newcommand{\storWideFinalLo}{238}
\newcommand{\storWideFinalHi}{676}
\newcommand{\storNarrowFinalLo}{47}
\newcommand{\storNarrowFinalHi}{106}
\newcommand{\storNarrowRatioLo}{2.7}
\newcommand{\storNarrowRatioHi}{6.3}
\newcommand{\storCeBinKB}{381}
\newcommand{\storTsEightKB}{62}

\newcommand{\probeNarrowMMHi}{0.035}

\newcommand{\probeNarrowSlLo}{0.012}
\newcommand{\probeNarrowSlHi}{0.048}

\newcommand{\probeNarrowVidLo}{0.007}
\newcommand{\probeNarrowVidHi}{0.038}

\newcommand{\probeWideMMLo}{0.002}
\newcommand{\probeWideMMHi}{0.003}

\newcommand{\probeWideSlLo}{0.000}
\newcommand{\probeWideSlHi}{0.004}

\newcommand{\probeWideVidLo}{$-$0.001}
\newcommand{\probeWideVidHi}{0.002}

\newcommand{\cluKept}{78}
\newcommand{\cluCorrN}{86}
\newcommand{\cluLost}{eight}

\begin{document}

\title{Already Compressed: A Study of Projection Heads and Index Compression in Visual Late-Interaction Retrieval}
\titlerunning{Projection Heads and Index Compression}

\newif\ifanon
\anonfalse
\ifanon
  \author{Anonymous Author(s)}
  \authorrunning{Anonymous}
  \institute{Anonymous Institution\\ \email{anonymous@example.org}}
\else
  \AtEndDocument{\typeout{^^J*** ANONYMITY: \string\anonfalse -- this PDF carries the real
    author block. Flip \string\anontrue{} before submitting to a double-blind venue.^^J}}
  \author{Michal Pr\r{u}\v{s}ek\inst{1,2} \and
  Maty\'a\v{s} Vesel\'y\inst{1} \and
  Ji\v{r}\'i Franc\inst{1}}
  \authorrunning{M. Pr\r{u}\v{s}ek et al.}
  \institute{Faculty of Nuclear Sciences and Physical Engineering,\\
  Czech Technical University in Prague, Prague, Czech Republic \and
  Institute of Information Theory and Automation,\\
  Czech Academy of Sciences, Prague, Czech Republic}
\fi

\newif\ifartifact
\artifacttrue
\newcommand{\artifacturl}{https://github.com/michalprusek/Compression}
\ifartifact\else
  \AtEndDocument{\typeout{^^J*** ARTIFACT: \string\artifactfalse -- the availability statement
    promises the package instead of linking it. Flip \string\artifacttrue{} once the repository
    is public. ***^^J}}
\fi

\newif\ifsupp
\suppfalse

\maketitle

\begin{abstract}
Visual late-interaction retrievers store one vector per image patch, so their indexes are large, and released checkpoints differ widely in how much post-hoc compression they tolerate. Many checkpoints (projected) end in a linear projection head that maps each backbone hidden state to a much shorter stored vector; others (head-less) store the hidden state itself. The head narrows the vector before the index is built, so a projected index arrives already compressed, its headroom for post-hoc compression largely spent. Across eleven checkpoints and three corpora, binarizing the index to one bit per dimension, an eighth of its int8 size, costs head-less checkpoints at most \probeWideMax{} nDCG@10 and projected ones \probeNarrowVidLo{} to \probeNarrowSlHi{}. We certify a compressed index when a non-inferiority test, corrected over all \battN{} tests, puts its loss below a margin of 0.01 nDCG@10: on ViDoRe this eightfold reduction is certified for every head-less checkpoint, while the largest reduction we certify for a projected one is \storNarrowRatioLo{}--\storNarrowRatioHi$\times$. Two within-checkpoint interventions isolate the bottleneck: cutting a head-less checkpoint to 128 dimensions removes its headroom, and bypassing the head of four projected checkpoints restores it on ViDoRe and, for two of them, yields an index both smaller and better than the released native one. On head-less ColEmbed, PCA to 1,024 directions before binarization shrinks the index 32$\times$ at unchanged nDCG@10. Whether a checkpoint has a head can be read off its weights and predicts the headroom; the chosen compression still has to be certified on the target corpus.

\end{abstract}

\section{Introduction}\label{sec:intro}
A late-interaction retriever keeps one vector per token. For page images that means one vector
per vision-transformer patch. This improves
single-stage retrieval on visually rich documents~\cite{faysse2025colpali,vidore2}, but a page
costs \ppLo\,KB on the cheapest of our eleven checkpoints and \ppHi\,MB on the largest, against
about 8\,KB for a single-vector dense bi-encoder. Post-hoc compression, applied to the stored
vectors without retraining, recovers part of that gap, but checkpoints differ widely in how much they can take. Can we know
how far a checkpoint's index will compress before we measure a collection, and with which method?

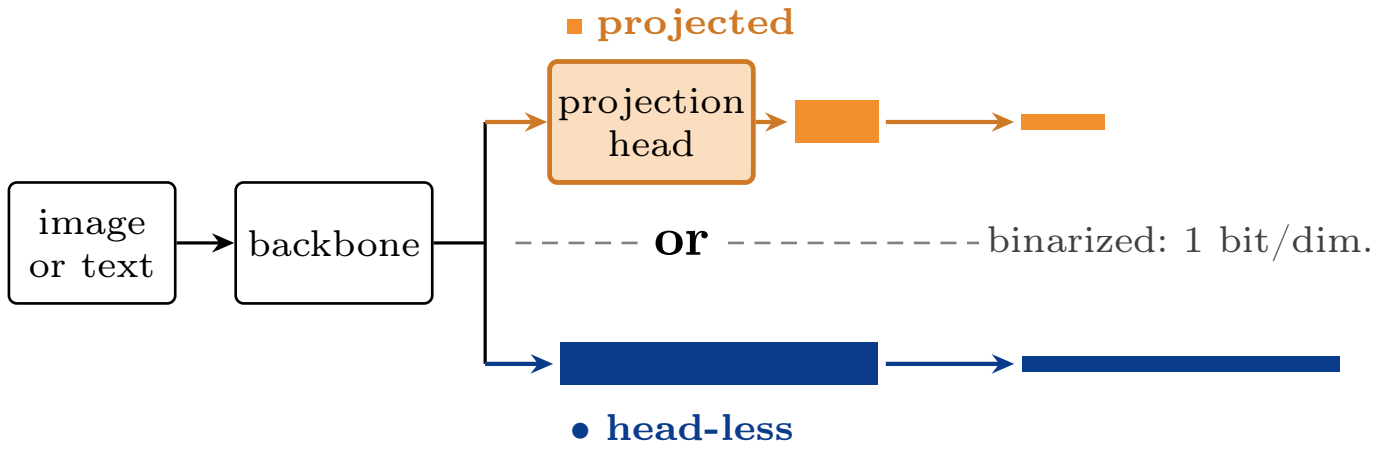
\begin{figure}[tb]
\centering
\providecolor{paperblue}{HTML}{0B3C8C}
\providecolor{paperorange}{HTML}{F28E2B}
\begin{tikzpicture}[
    x=1cm, y=1cm, font=\scriptsize, >={Stealth[length=4.2pt,width=3.6pt]},
    box/.style={draw, rounded corners=1.5pt, line width=0.5pt, align=center,
                minimum height=0.8cm, inner sep=1.5pt},
    flow/.style={->, line width=0.6pt}]
  \colorlet{pr}{paperorange!85!black}
  \node[box, minimum width=1.10cm] (in) at (0.55,0) {image\\or text};
  \node[box, minimum width=1.30cm] (bb) at (2.15,0) {backbone};
  \draw[flow] (in) -- (bb);
  \draw[line width=0.6pt] (bb.east) -- (3.15,0);
  \draw[line width=0.6pt] (3.15,0.8) -- (3.15,-0.8);
  \node[box, minimum width=1.25cm, draw=pr, line width=0.9pt, fill=paperorange!30]
        (head) at (4.25,0.8) {projection\\head};
  \draw[flow, pr, line width=0.8pt] (3.15,0.8) -- (head.west);
  \draw[flow, pr, line width=0.8pt] (head.east) -- (5.15,0.8);
  \fill[paperorange] (5.2,0.66) rectangle (5.75,0.94);
  \node[anchor=south, text=pr] at (4.45,1.22) {\glyphPR\ \textbf{projected}};
  \draw[flow, paperblue, line width=0.8pt] (3.15,-0.8) -- (3.6,-0.8);
  \fill[paperblue] (3.65,-0.94) rectangle (5.75,-0.66);
  \node[anchor=north, text=paperblue, align=center] at (4.45,-1.02)
        {\glyphHL\ \textbf{head-less}};
  \draw[gray, densely dashed, line width=0.5pt] (3.35,0) -- (8.8,0);
  \node[fill=white, inner sep=2pt, font=\normalsize\bfseries] at (4.45,0) {or};
  \draw[flow, pr, line width=0.8pt] (5.8,0.8) -- (6.65,0.8);
  \fill[paperorange] (6.7,0.75) rectangle (7.25,0.85);
  \draw[flow, paperblue, line width=0.8pt] (5.8,-0.8) -- (6.65,-0.8);
  \fill[paperblue] (6.7,-0.85) rectangle (8.8,-0.75);
  \node[fill=white, inner sep=1.5pt, text=black!75] at (7.75,0) {binarized: 1 bit/dim.};
\end{tikzpicture}
\caption{A projection head narrows each vector before the index is built, spending headroom that post-hoc compression would otherwise use.
Each index stores \emph{either} the head's narrow output (projected, \glyphPR) \emph{or} the wide hidden state (head-less, \glyphHL, or a bypassed head); never both.}
\label{fig:pipeline}
\end{figure}

Many checkpoints end in a \emph{projection head}, a linear layer that maps each backbone hidden
state (the output vector for one patch) to a shorter stored vector; in our checkpoints, from 768
to 4{,}096 dimensions to 128 or 320 (\cref{fig:pipeline}). A \emph{head-less} checkpoint stores
the hidden state itself, a \emph{projected} one the head's output. Eight of our eleven
checkpoints are projected and three are head-less. The head acts before the index is built, so
the narrowing happens before any compression method runs.

Prior work suggests that this narrowing matters: for one-bit codes of randomly rotated vectors,
the similarity error shrinks roughly as $1/\sqrt{d}$ with width $d$~\cite{gao2024rabitq}, though
that guarantee covers neither raw coordinate signs nor MaxSim scoring.
For visual late-interaction checkpoints, we know of no measurement of how much of the
binarization loss the head causes, or whether removing the head undoes it.

\begin{figure}[tb]
\centering
\includegraphics[width=\linewidth]{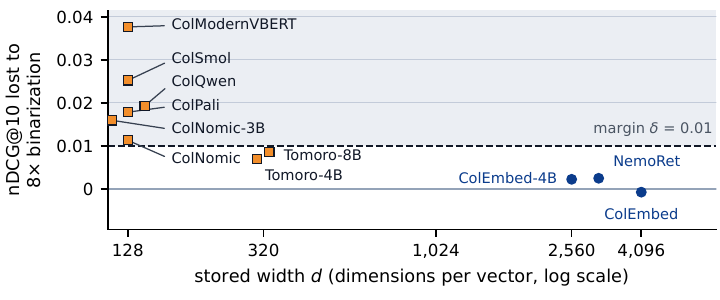}
\caption{Head-less checkpoints lose almost nothing to $8\times$ binarization; every projected one loses more. ViDoRe, 19k pages; losses against each checkpoint's uncompressed int8 index. Blue circles (\glyphHL): head-less; orange squares (\glyphPR): projected; dashed line: margin $\delta=0.01$.}
\label{fig:claim}
\end{figure}

\textbf{What we find.}\footnote{Code, run metadata, per-query scores for the \battN{} tests, table scripts and a statistical supplement\ifartifact{} are at \url{\artifacturl}\else{} will be released upon publication\fi. Every result stated here without a table or figure is documented there.}
A projection head spends much of a checkpoint's post-hoc compression budget before the index is built. We
call that budget \emph{headroom}: how much further the checkpoint's uncompressed index can shrink
and stay certified, that is, lose less than a margin of $\delta=0.01$ nDCG@10 under a non-inferiority
test corrected across the test family (\cref{sec:setup}). We binarize every checkpoint ($8\times$: one bit per
dimension in place of one int8 byte) and measure the nDCG@10 each loses against its own uncompressed index.
Across our three corpora, the three head-less checkpoints lose at most \probeWideMax{}. The eight
projected checkpoints lose \probeNarrowVidLo{} to \probeNarrowSlHi{}, and none that stores 128
dimensions loses less than the margin. \Cref{fig:claim} shows the gap on ViDoRe~v3~\cite{vidore3} at
19k pages. 

\textbf{Is it only width?} Width matters, and
ColSNAP~\cite{colsnap2026} attributes ColPali's larger loss
under trained pooling than ColEmbed-4B's~\cite{colembed2026}
to its 128 against 2{,}560 dimensions, but at a fixed width
the loss depends on which directions are kept. Cut to 128 dimensions on ViDoRe at 19k pages, head-less ColEmbed loses
\rpBinOneTwoEight{} nDCG@10 to binarization after a random orthogonal projection, 0.047 after
keeping the first coordinates and \pcaBinOneTwoEight{} after PCA, each against its own
128-dimensional vectors before binarization. ColPali's 128-dimensional head output loses
\eTwoCpHead{}, and PCA to 128 dimensions on the same hidden state \eTwoCpPca{} (\cref{tab:bottleneck}).

Less headroom does not mean a larger index. Projected checkpoints end at a fraction of the head-less
checkpoints' binarized bytes: on ViDoRe at 19k pages, \storNarrowFinalLo--\storNarrowFinalHi\,KB per page against
\storWideFinalLo--\storWideFinalHi\,KB (\cref{sec:practical}).

\section{Background and Related Work}\label{sec:background}

\textbf{Late interaction and its index.}
MaxSim scores a page by letting each $\ell_2$-normalized query term vector $\mathbf{q}_i$ pick the
patch vector $\mathbf{d}_j$ that matches it best,
$S(Q,D)=\sum_{i}\max_{j}\langle \mathbf{q}_i,\mathbf{d}_j\rangle$. Any patch may be a best match, so the index keeps
every patch vector, and a page costs
$n_d\cdot d\cdot b$ bytes: $n_d$ patches, $d$ the width (dimensions) of each stored vector and $b$ bytes per
coordinate ($b=1$ for int8, $b=1/8$ for one bit). Each method we study shrinks one factor; width alone does not set index size, as the six 128-dimensional checkpoints
differ more than twofold in patches per page (\cref{tab:models}).

\textbf{Deployment setting.}
We study collections of 500 to 150{,}000 pages under exhaustive
MaxSim scoring of the compressed representations; approximate search and reranking are out of
scope. At 150k pages, ColEmbed's int8 index occupies \gbWide\,GB, against
59\,GB after binarization.\footnote{We write GB for $10^9$ bytes; KB is 1{,}024 bytes and MB 1{,}024\,KB.} Binarized ColPali indexes are used in practice: Vespa reports nDCG@5 on DocVQA falling from 52.4 to 49.5 under a Hamming MaxSim~\cite{bergum2024vespa,vespa2024docvqa}, and ColEmbed~V2's report keeps 96.0\% and 95.4\% of nDCG@10 with trained 512- and 128-d projections (post-hoc PCA: 99.6\% and 96.4\% here, other protocol) and notes that one-bit codes at 128 dimensions need further testing~\cite{colembed2026};
 both are point estimates without a margin, and keeping float document vectors for rescoring would forfeit the savings we measure.
A dense
alternative, reranking the top 20 of the bi-encoder Qwen3-VL-Embedding-8B with
Qwen3-VL-Reranker-8B~\cite{qwen3vlembed}, reaches \rerankWide{} nDCG@10 on ViDoRe at 19k pages,
against \ceFullWide{} for ColEmbed with no second stage, but on an L40S card the reranker takes
\rerankPerQuery\,s per query, far beyond an interactive latency budget, while exhaustive MaxSim over the same 19k pages takes \latNineteenK\,ms for ColNomic (\parCnFullNdcg{}); for compression we claim storage, not speed.

\textbf{Compressing late-interaction indexes.}
Index size has been the cost of late interaction since ColBERT~\cite{khattab2020colbert}; text
retrieval compresses it~\cite{santhanam2022colbertv2,nardini2024emvb}, speeds search~\cite{santhanam2022plaid} or trains for
token retrieval~\cite{lee2023xtr}.
ColPali brought late interaction to document images~\cite{faysse2025colpali}. Current
benchmarks~\cite{vidore2,vidore3,mmdocir2025} evaluate such retrievers at fixed collection sizes only.
We compress only \emph{post hoc}. By the factor of $n_d\cdot d\cdot b$ shrunk, pooling, pruning and per-document spectral subspaces store fewer vectors per page~\cite{clavie2024tokenpooling,ma2025lightcolpali,docpruner2025,briefcomparison2026,colchunk2026,sap2026,anchorfold2026,s2026eigenli}, dimensionality reduction fewer dimensions, which text ColBERT tolerates down to 24 dimensions when trained for it~\cite{khattab2020colbert,hofstatter2022colberter} and scalar and vector quantization fewer bits per coordinate~\cite{jegou2011pq,caspari2026corect,yang2026colbertsar,bach2025hpc}. We retrain nothing, unlike methods that train encoders for shortening or thinning~\cite{kusupati2022matryoshka,mmmatryoshka2026,crisp2025,constbert2025,metaembed2025,causalembed2026,josef2026learntopool}.

\textbf{The closest studies.}
Two studies report little loss at high compression
ratios~\cite{prunemerge2026,anymodality2026compression}; neither varies collection
size or tests \emph{non-inferiority}, i.e.\ whether the loss stays below a
margin fixed in advance.
Qin et al.~\cite{anymodality2026compression} shrink $n_d$ to a fixed budget per document;
their best, trained compressor keeps 97\% of effectiveness on average and 94.5\% on ViDoRe~v2~\cite{vidore2}.
Yan et al.~\cite{prunemerge2026} prune and then merge patches on ColQwen2.5, ColNomic (both
projected) and Jina-v4 (not evaluated here). Comparing nDCG@5 point estimates without a margin, they report
\emph{near-lossless} results, on average, until 60--70\% of patch vectors are removed.
Both ask how few vectors a page needs; we ask why the same compression costs checkpoints
differently (\cref{sec:checkpoint}) and certify at a fixed margin (\cref{sec:setup}).

\textbf{Scale and statistical evidence.}
Compression may cost more as a collection grows: false positives rise with collection size, and
faster for lower-dimensional representations~\cite{reimers2021curse}. CoRECT~\cite{caspari2026corect} studies this for
single-vector text retrievers up to 100\,M passages, but compares methods rather than certifying a checkpoint, and reports a loss as negligible when a test finds no significant drop. Following IR work on power, multiplicity and equivalence
testing~\cite{sakai2016power,urbano2019significance,carterette2012multiple,sakai2025equiv}, our
test must show the loss is small. Schlatt et al.\ apply a two-sided $\pm0.05$
equivalence test to pruned text ColBERT~\cite{schlatt2026pruning}; ours is one-sided
(\cref{sec:setup}).
\section{Experimental Design}\label{sec:setup}

\begin{table}[tb]
\caption{Checkpoints by backbone family. $d$: stored width (and bytes per vector at int8).
Head reduction: head input width over $d$ ($1\times$: no head).
$8\times$ bin loss: nDCG@10 loss under binarization on ViDoRe.
Patches: mean vectors per page.}
\label{tab:models}
\centering
\scriptsize\renewcommand{\arraystretch}{0.92}
\setlength{\tabcolsep}{1.8pt}
\begin{tabular}{@{}llrrrrr@{}}
\toprule
 & & & B/token & Head & $8\times$ bin & Patches \\
Backbone & Encoder & Params & ($d$) & reduction & loss & per page \\
\midrule
Llama-3.2~\cite{grattafiori2024llama3} & NemoRet~\cite{nemoretriever2025} & 4B & 3{,}072 & $1\times$ & 0.002 & 1{,}802 \\
\cmidrule{1-7}
\multirow{4}{*}{Qwen3-VL~\cite{qwen3vl2025}} & ColEmbed~\cite{colembed2026} & 8B & 4{,}096 & $1\times$ & $-0.001$ & 763 \\
 & ColEmbed-4B~\cite{colembed2026} & 4B & 2{,}560 & $1\times$ & 0.002 & 763 \\
 & Tomoro-8B~\cite{tomoro2026} & 8B & 320 & $12.8\times$ & 0.008 & 1{,}252 \\
 & Tomoro-4B~\cite{tomoro2026} & 4B & 320 & $8\times$ & 0.007 & 1{,}252 \\
\cmidrule{1-7}
\multirow{3}{*}{Qwen2.5-VL~\cite{qwen25vl}} & ColNomic~\cite{colnomic2025} & 7B & 128 & $28\times$ & 0.011 & 2{,}270 \\
 & ColNomic-3B~\cite{colnomic2025} & 3B & 128 & $16\times$ & 0.016 & 2{,}270 \\
 & ColQwen~\cite{colqwen25modelcard} & 3B & 128 & $16\times$ & 0.019 & 2{,}270 \\
\cmidrule{1-7}
PaliGemma~\cite{beyer2024paligemma} & ColPali v1.3~\cite{faysse2025colpali} & 3B & 128 & $16\times$ & 0.018 & 1{,}031 \\
\cmidrule{1-7}
ModernVBERT & ColModernVBERT~\cite{modernvbert2025} & 250M & 128 & $6\times$ & 0.038 & 1{,}023 \\
\cmidrule{1-7}
SmolLM2~\cite{allal2025smollm2} & ColSmol~\cite{colsmol2025} & 500M & 128 & $7.5\times$ & 0.025 & 1{,}013 \\
\bottomrule
\end{tabular}

\end{table}

\textbf{Checkpoints and projection heads.}
\Cref{tab:models} lists eleven released checkpoints from six backbone families. The
\emph{head} projects the backbone hidden state to the stored vector. A \emph{head-less} checkpoint stores the hidden state itself
(head reduction $1\times$); a \emph{projected} one stores the head's narrower output.
Only Tomoro's two heads were trained in full. Five are a base matrix,
documented as random initialization for four, plus a trained rank-32 update whose norm is
3--16\% of the base's. ColSmol's released head is identical to its base checkpoint's untrained one.
The three Qwen2.5-VL checkpoints (ColNomic, ColNomic-3B, ColQwen) run at about
1.8 megapixels per page, above their default; at the default they still lose 0.015--0.024 under
$8\times$ binarization. All eleven run on all three corpora. Identifiers and licenses are in
\suppref{app:models}.

\textbf{Corpora and query sets.}
ViDoRe~v3~\cite{vidore3} has 2{,}419 human-judged English
queries over 19k pages; MMDocIR~\cite{mmdocir2025} has 1{,}658 queries over 20{,}395 pages.
The third corpus has \slidesPages{} slides from \slidesDecks{} financial and technical
decks~\cite{realmmrag2025}; a vision-language model wrote each of its \slidesQueries{} queries
from one \emph{gold} slide, the only one that counts as a hit, and they are not human-judged.
On a 92-query pilot with \emph{distractors}~\cite{caspari2026corect} (unjudged pages presumed
irrelevant) from 500 to 150k pages, too small to certify (median detectable effect 2.6 points), a
conventional two-sided test finds no significant loss in \biteDeepNS{} of \biteDeepN{} compressed
evaluations, \biteDeepRef{} of which our test does not certify.
Certificates use all 2{,}419 ViDoRe queries at 19k, 40k and 150k pages,
and all MMDocIR and slide queries. A strictly nested 19k--150k series over the same 2{,}419
queries gives the slope bound of \cref{sec:corpus}.

\textbf{Methods.}
Token pooling (pool-$p$)~\cite{clavie2024tokenpooling} merges similar patch vectors down to
$p\%$. PCA-$k$~\cite{dimreduction2024} projects each vector onto $k$ directions; we fit
it without centering, because patch vectors share a large mean component and centering costs
up to ten nDCG points. Product quantization (PQ)~\cite{jegou2011pq} stores $M$
one-byte codes. Binarization (bin) keeps the sign of each page-vector
coordinate, $8\times$ below int8, while queries stay at full precision; bin+$h$ keeps the $h$
leading coordinates of the uncentered PCA basis at int8, the signs of the rest and 4 bytes of scales. EigQ-$b$, a transform code~\cite{huang1963transform,ge2014opq}, rotates each vector into the uncentered eigenbasis, scales each coordinate, and stores $b$ bits
each on a Lloyd--Max grid~\cite{lloyd1982quantization,max1960quantizing}
(EigQ-3, -2, -1: $2.7\times$, $4\times$, $8\times$). Residual quantization
(ResQ-$b$)~\cite{santhanam2022colbertv2} stores a coarse centroid index and a residual at $b$ bits per coordinate.
Bases and codebooks are fitted on the scored corpus without queries or judgments; fitted on
another corpus, they shift losses by up to 0.0062 (PCA) and 0.03 (codebooks, EigQ scales), one reason to certify on the target corpus. A \emph{recipe} is one method applied to one checkpoint; it is the
unit we test and certify.

\textbf{Native index and loss.}
We cache embeddings in int8. This \emph{native index} is the reference for size and quality,
so ratios are conservative: an fp16 reference would double them. A recipe's \emph{loss} is the mean over queries of
$d_q=\mathrm{nDCG@10}_q^{\mathrm{native}}-\mathrm{nDCG@10}_q^{\mathrm{compressed}}$.
Aggregate Recall@10 and MRR@10 losses have the sign of the nDCG@10 loss in 312 and 333 of the \battN{} tests. Int8 and full-precision page scores agree (Spearman ${>}0.999$) except for ColEmbed and ColEmbed-4B
(both \parityQwen{}), whose ViDoRe binarization certificates hold from fp16; their MMDocIR and ${\geq}40$k
ones rest on int8.

\textbf{Certifying quality preservation.}\label{sec:cert}
A non-significant conventional test may reflect low power, so we use a one-sided non-inferiority
test~\cite{schuirmann1987tost,wellek2010equivalence,sakai2025equiv}.
We \emph{certify} a recipe when we reject, at margin $\delta=0.01$ (one nDCG point),
\begin{equation}\label{eq:h0}
  H_0:\ \mathbb{E}[d_q]\ge\delta \quad\text{against}\quad
  H_1:\ \mathbb{E}[d_q]<\delta .
\end{equation}
A paired Monte-Carlo randomization test~\cite{smucker2007significance} flips the signs of the
margin-shifted losses $d_q-\delta$ independently $B=\battNperm{}$ times, with
$p=(\text{hits}+1)/(B+1)$~\cite{phipson2010permutation}; cells within three Monte-Carlo errors
of the corrected level are re-run with $10^7$ flips, resolving every per-query verdict. Exact validity needs their joint
distribution to be flip-invariant at the null boundary~\cite{ernst2004permutation,good2005permutation},
which is not guaranteed, so certificates are approximate.
A one-sided $t$-test and a bootstrap-$t$ agree with it on every nominal and corrected
decision; with $n\ge1{,}658$ queries both are studentized means whose skewness correction is
$O(n^{-1/2})$.
Inverting the test over the margin gives the one-sided upper confidence bounds in
\cref{tab:probe}; a bound below $\delta$ supports non-inferiority, but failure to certify
does not establish inferiority. The mirror test, of $H_0:\ \mathbb{E}[d_q]\le\delta$, gives lower
bounds: a corrected lower bound above $\delta$ establishes a loss above the margin (Fail), and a
recipe with neither bound clear of $\delta$ is inconclusive. Another $\delta$ changes how many cells
of \cref{tab:probe} pass, never puts a projected cell before a head-less one: head-less bounds
reach 0.0102, all others start at 0.0136.
A certificate bounds the mean, not every query: under certified binarized ColEmbed (ViDoRe),
\tailCeHurt\% of queries score lower, by \tailCeMean{} on average, and about as many gain as much.

\textbf{Test family.}
All \battN{} tests form one \emph{test family}, corrected by Bonferroni rather than Holm, so that
each test has one fixed level that inverts into the simultaneous bounds of \cref{tab:probe}. A recipe with $p<0.05/\battN{}\approx1.45\times10^{-4}$ is
\emph{certified under correction}; one with $p<0.05$ only is
\emph{nominally certified}.
Unqualified, ``certified'' means certified under correction.
The margin and the test were fixed before the first test of the family.
To check dependence between queries, one sign flip per deck or source document
(\emph{clustered flips}) yields 79 certificates under correction against \cluCorrN{} with
per-query flips. Three clustered
decisions, including NemoRet's MMDocIR binarization, stay unresolved at
$10^7$ flips. The head-less checkpoints' ViDoRe binarization certificates at 19k survive clustering.

Unless stated otherwise, every loss below is against the checkpoint's own native index, and
every verdict is tested at this family's corrected level.

\section{Does the Head Spend the Compression Budget?}\label{sec:checkpoint}
The claim is refuted here if projected checkpoints lose as little to $8\times$ binarization as
head-less ones, or if changing what one checkpoint stores leaves its loss unchanged. Losses are on
ViDoRe at 19k pages unless another corpus is named.

\begin{table}[tb]
\centering
\caption{Under $8\times$ binarization every head-less checkpoint is at least nominally certified
on every corpus, and no projected checkpoint is certified under correction on any.
\emph{Loss}: mean nDCG@10 lost against the native index; \emph{Bound}: its Bonferroni-adjusted
one-sided upper confidence bound. Verdicts at the margin $\delta=0.01$: Pass, certified under correction; Nom., nominally certified; ?,
inconclusive; Fail, loss established above the margin.
All queries of each corpus (\cref{sec:setup}).}
\label{tab:probe}
\scriptsize\renewcommand{\arraystretch}{0.88}\setlength{\tabcolsep}{1.75pt}
\begin{tabular}{@{}lc@{\hspace{5pt}}rrc@{\hspace{6pt}}rrc@{\hspace{6pt}}rrc@{}}
\toprule
 & Stored & \multicolumn{3}{c@{\hspace{6pt}}}{ViDoRe} & \multicolumn{3}{c@{\hspace{6pt}}}{MMDocIR} & \multicolumn{3}{c@{}}{Slides} \\
\cmidrule(lr){3-5}\cmidrule(lr){6-8}\cmidrule(l){9-11}
Encoder & $d$ & Loss & Bound & Verdict & Loss & Bound & Verdict & Loss & Bound & Verdict \\
\midrule
\multicolumn{11}{@{}l}{\emph{No projection head}} \\
ColEmbed$^{a}$ & 4{,}096 & $-$0.0008 & 0.0047 & Pass & 0.0022 & 0.0099 & Pass$^{b}$ & 0.0002 & 0.0061 & Pass \\
NemoRet & 3{,}072 & 0.0024 & 0.0067 & Pass & 0.0029 & 0.0090 & Pass$^{b}$ & 0.0012 & 0.0056 & Pass \\
ColEmbed-4B$^{a}$ & 2{,}560 & 0.0022 & 0.0073 & Pass & 0.0022 & 0.0102 & Nom. & 0.0043 & 0.0101 & Nom. \\
\midrule
\multicolumn{11}{@{}l}{\emph{Projection head}} \\
Tomoro-8B & 320 & 0.0085 & 0.0149 & ? & \fillTsEightMM{} & \fillTsEightMMBound{} & ? & 0.0135 & 0.0217 & ? \\
Tomoro-4B & 320 & 0.0070 & 0.0136 & Nom. & \fillTsFourMM{} & \fillTsFourMMBound{} & ? & 0.0123 & 0.0215 & ? \\
ColNomic & 128 & 0.0114 & 0.0186 & ? & 0.0211 & 0.0326 & ? & 0.0189 & 0.0284 & ? \\
ColNomic-3B & 128 & 0.0159 & 0.0248 & ? & \fillCnbMM{} & \fillCnbMMBound{} & Fail & 0.0359 & 0.0478 & Fail \\
ColQwen & 128 & 0.0193 & 0.0278 & Fail & 0.0195 & 0.0306 & ? & 0.0328 & 0.0463 & Fail \\
ColPali & 128 & 0.0178 & 0.0265 & ? & 0.0248 & 0.0373 & Fail & 0.0375 & 0.0511 & Fail \\
ColModernVBERT & 128 & 0.0377 & 0.0494 & Fail & 0.0352 & 0.0514 & Fail & 0.0469 & 0.0617 & Fail \\
ColSmol & 128 & 0.0252 & 0.0351 & Fail & 0.0338 & 0.0480 & Fail & 0.0478 & 0.0629 & Fail \\
\midrule
\multicolumn{11}{@{}l}{\emph{Truncation control}} \\
ColEmbed-d128 & 128 & 0.0469 & 0.0585 & Fail & 0.0625 & 0.0813 & Fail & 0.0646 & 0.0803 & Fail \\
\bottomrule
\end{tabular}

\smallskip
\parbox{\linewidth}{\raggedright
$^{a}$Against the native index re-normalized to unit norm, the loss is 0.001 (ColEmbed) and 0.002 (ColEmbed-4B) on ViDoRe and 0.005 (ColEmbed, then nominal) on MMDocIR.
$^{b}$Under clustered flips (one sign per source document): not certified under correction for
ColEmbed ($p=1.7\times10^{-4}$), unresolved at $10^7$ flips for NemoRet.}
\end{table}

\textbf{Checkpoints under one compression.}
On ViDoRe the three head-less checkpoints lose \probeWideVidLo{} to \probeWideVidHi{} nDCG@10
(note a: 0.001 to 0.002 against a unit-norm reference), and all three pass the corrected criterion. The eight projected ones lose \probeNarrowVidLo{} to
\probeNarrowVidHi{}, and none passes. Not passing is not failing: for three the
loss is established above the margin, four are inconclusive, and Tomoro-4B is certified only nominally (\cref{tab:probe}).

\textbf{Backbone, size, or vendor?}
On the shared Qwen3-VL 8B backbone, head-less ColEmbed loses $-0.001$ (certified) and Tomoro-8B,
with a 320-dimensional head, \tsEightBin{} (inconclusive). %
On six same-backbone pairs (Tomoro-8B against ColEmbed, Tomoro-4B against ColEmbed-4B, on all three
corpora) the projected checkpoint loses 0.005 to 0.013 more per query (Holm
$p\le0.034$). Model size alone does not explain this either: ColNomic-3B loses \cnbBin{}, projected like its 7B
sibling. But the head-less checkpoints all come from NVIDIA and differ from the projected ones in training and width.
We therefore change only what one checkpoint stores: we add a \emph{bottleneck} (any map to fewer
dimensions, trained or not) to a head-less checkpoint, and remove the head from projected ones.

\begin{table}[tb]
\centering
\caption{At a fixed stored width, the loss to $8\times$ binarization depends on which directions
are kept, and no released head loses less than PCA in point estimate. ViDoRe, 19k pages; losses are against the
unbinarized reduced vectors, whose nDCG@10 is in parentheses. PCA-$d$ is uncentered; the first-coordinate row is re-embedded; the 128-dimensional head rows use cached hidden states,
so they can differ from \cref{tab:probe} in the third decimal.}
\label{tab:bottleneck}
\scriptsize\renewcommand{\arraystretch}{0.92}\setlength{\tabcolsep}{5pt}
\begin{tabular}{@{}lcc@{}}
\toprule
\emph{ColEmbed cut to $d$ dimensions, no training} & $d=320$ & $d=128$ \\
\midrule
Random projection & \rpBinThreeTwenty{} (0.621) & \rpBinOneTwoEight{} (0.589) \\
First $d$ coordinates & 0.016 (0.619) & 0.047 (0.574) \\
PCA-$d$ & \pcaBinThreeTwenty{} (0.629) & \pcaBinOneTwoEight{} (0.612) \\
\midrule
\emph{Released head against PCA-$d$} & Released head & PCA-$d$ \\
\midrule
ColPali ($d=128$) & \eTwoCpHead{} (0.473) & \eTwoCpPca{} (0.470) \\
ColModernVBERT ($d=128$) & \eTwoCmvbHead{} (0.426) & \eTwoCmvbPca{} (0.440) \\
ColSmol ($d=128$) & 0.025 (0.464) & 0.022 (0.476) \\
Tomoro-8B, PCA-320 on ColEmbed ($d=320$) & \eOneTomHi{} (0.629) & \eOneHi{} (0.629) \\
Tomoro-4B, PCA-320 on ColEmbed-4B ($d=320$) & \eOneTomLo{} (0.614) & \eOneLo{} (0.611) \\
\bottomrule
\end{tabular}
\end{table}

\textbf{Imposing a bottleneck.}
ColEmbed-d128 keeps ColEmbed's first 128 coordinates and re-normalizes, without training. Vendor and training are unchanged, yet the ViDoRe loss rises to
0.047, established above the margin, on MMDocIR from 0.002 to 0.063, and on slides from 0.000 to 0.065 (\cref{tab:probe}).

\textbf{Removing the head.}
A \emph{bypassed} checkpoint is a projected one whose queries and pages are re-embedded to store
the hidden state its head reads; nothing else changes.
We bypassed four checkpoints on ViDoRe at 19k pages only: ColModernVBERT, ColPali and ColSmol,
from three backbone families, and ColNomic.
The first three lose less, by 0.021 or more per query (Holm $p<10^{-4}$): ColModernVBERT \preCmvbPar{} to
\preCmvbPre{}, ColPali \preCpPar{} to \preCpPre{}, ColSmol \preCsPar{} to \preCsPre{}
(\cref{tab:storage}); all three are certified. ColNomic falls from \preCnPar{} to \preCnPre{}
(certified, $p\approx10^{-5}$, the floor).
All four $p$-values are below the test family's Bonferroni level.
Three bypassed losses are negative (the index scores slightly higher
binarized; one-sided $p\le0.012$, uncorrected); \cref{sec:production} offers a hypothesis.

\textbf{Width, directions, or training?}
Without a head, similar widths lose
alike in point estimate: ColEmbed PCA-reduced to 1{,}024 or 512 dimensions loses \pcaBinKilo{}
and \pcaBinHalfKilo{} against the reduced index, like the bypassed states of ColModernVBERT (768)
and ColSmol (960) above. But at 128 and 320 dimensions a random projection of ColEmbed loses
more than PCA, and its first coordinates lie between them (\cref{tab:bottleneck}, top). Does a released head
lose less than PCA at the same width (\cref{tab:bottleneck}, bottom)? On the same hidden state, PCA-128 binarizes better than the released head
on ColPali and ColModernVBERT and is inconclusive on ColSmol, whose head equals its
random initialization. Against Tomoro's fully trained 320-dimensional heads, PCA-320 on the same
backbones (ColEmbed, ColEmbed-4B) is inconclusive on both pairs, and equivalence is not shown.  PCA also retrieves about as well: at the head's width it scores within 0.003 of the released head or above it on all five rows of \cref{tab:bottleneck} (point estimates only), as unsupervised PCA rivalled trained linear layers on single-vector DPR~\cite{ma2021simple}.

On ViDoRe at 19k pages, cutting ColEmbed to 128 dimensions removes its headroom, and
removing the head from four projected checkpoints restores it.

\section{Storage–Quality Trade-offs}\label{sec:practical}
\begin{figure}[b]
\centering
\includegraphics[width=\linewidth]{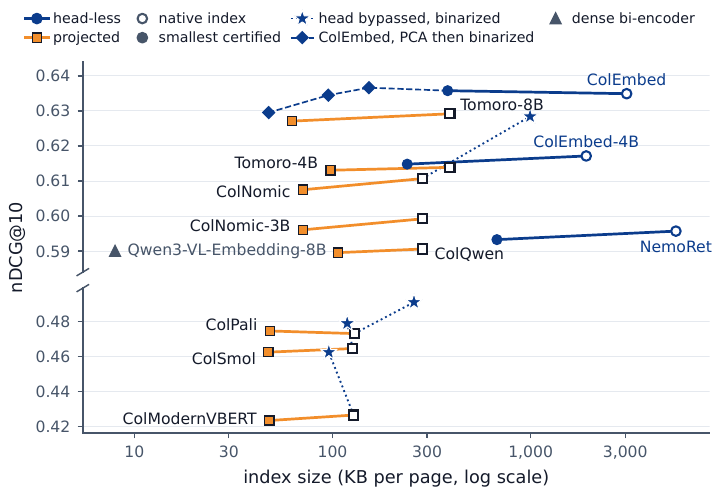}
\caption{Within the test family, head-less checkpoints shrink further, yet projected checkpoints
end at fewer bytes per page (ViDoRe, 19k pages). Bypassed indexes are certified outside the test
family, ColEmbed's PCA compositions in their own family of three.}
\label{fig:frontier}
\end{figure}

The claim would be refuted here if a stronger method were certified under correction on a
projected checkpoint at the $8\times$ that binarization certifies on the head-less ones.

\textbf{Do stronger methods close the gap?}
Stronger methods help the projected checkpoints, but none reaches $8\times$ under correction.
EigQ-3 shrinks a native index $2.7\times$ and, on ViDoRe, is certified under correction on all eight projected
checkpoints; ColModernVBERT's certificate lapses when signs are flipped per source document
(dagger in \cref{tab:storage}). On ColEmbed-4B, a head-less checkpoint, EigQ-3 is not certified and is sensitive to its fitting sample
(on ViDoRe, 0.029 fitted on ViDoRe, $-0.001$ fitted on slides). NemoRet's EigQ-3 loses at
most 0.001 on each corpus, and binarization needs no fitted transform.
ResQ improves on EigQ on \resqNarrowN{} of the eight at 2--8\% more bytes; ResQ-1
($\resqOneRatio\times$ at 128 dimensions, $7.8\times$ at 320) is certified on none, and at $8\times$ only
EigQ-1 on ColNomic and binarization on Tomoro-4B are, nominally. Over all recipes and corpora the
largest ratio certified under correction is $4\times$ at 128 dimensions and $6.3\times$ at 320 (Tomoro-8B);
on projected checkpoints pooling reaches $2\times$, PCA and PQ nothing.

\begin{table}[tb]
\centering
\caption{ViDoRe, 19k pages. Certified: the smallest index of the test family's recipes on that checkpoint certified against the native one under correction. Composed rows: PCA to $k$ directions ($k{=}1{,}641$ holds 90\% of the energy outside the leading direction), then sign bits, in their own family of three (Bonferroni $0.05/3$); $^\ddagger$: $p=0.011$, below $0.05/3$, not $0.05/\battN$. $*$: certified outside the test family; $^\dagger$: lapses under clustered flips; $^\S$: derived size. Loss: from unrounded scores.}
\label{tab:storage}
\scriptsize\renewcommand{\arraystretch}{0.88}\setlength{\tabcolsep}{2pt}
\begin{tabular}{@{}lrrrlrrrr@{}}
\toprule
& & \multicolumn{2}{c}{Native} & \multicolumn{4}{c}{Certified} & \\
\cmidrule(lr){3-4}\cmidrule(lr){5-8}
Encoder & $d$ & KB/page & nDCG@10 & recipe & ratio & KB/page & nDCG@10 & Loss \\
\midrule
\multicolumn{9}{@{}l}{\emph{Head-less: the backbone hidden state is the stored vector}} \\
ColEmbed & 4{,}096 & 3{,}050 & 0.635 & bin & 8 & 381 & 0.636 & $-0.001$ \\
NemoRet & 3{,}072 & 5{,}406 & 0.596 & bin & 8 & 676 & 0.593 & 0.002 \\
ColEmbed-4B & 2{,}560 & 1{,}907 & 0.617 & bin & 8 & 238 & 0.615 & 0.002 \\
\multicolumn{9}{@{}l}{\emph{Projected: a head narrows it to 320 or 128 dimensions}} \\
Tomoro-8B & 320 & 391 & 0.629 & bin+8 & 6.3 & 62 & 0.627 & 0.002 \\
Tomoro-4B & 320 & 391 & 0.614 & EigQ-2 & 4 & 98 & 0.613 & 0.001 \\
ColNomic & 128 & 284 & 0.611 & EigQ-2 & 4 & 71 & 0.608 & 0.003 \\
ColNomic-3B & 128 & 284 & 0.599 & EigQ-2 & 4 & 71 & 0.596 & 0.003 \\
ColQwen & 128 & 284 & 0.591 & EigQ-3 & 2.7 & 106 & 0.590 & 0.001 \\
ColPali & 128 & 129 & 0.473 & EigQ-3 & 2.7 & 48 & 0.474 & $-0.002$ \\
ColModernVBERT & 128 & 128 & 0.426 & EigQ-3$^\dagger$ & 2.7 & 48 & 0.423 & 0.003 \\
ColSmol & 128 & 127 & 0.464 & EigQ-3 & 2.7 & 47 & 0.462 & 0.002 \\
\midrule
\multicolumn{9}{@{}l}{\emph{Head-less, PCA then binarized: ColEmbed, its own family of three tests}} \\
ColEmbed, $k{=}1{,}641$ & 4{,}096 & 3{,}050 & 0.635 & PCA$\to$bin* & 20 & 153 & 0.637 & $-0.002$ \\
ColEmbed, $k{=}1{,}024$ & 4{,}096 & 3{,}050 & 0.635 & PCA$\to$bin* & 32 & 95 & 0.635 & 0.000 \\
ColEmbed, $k{=}512$ & 4{,}096 & 3{,}050 & 0.635 & PCA$\to$bin*$^\ddagger$ & 64 & 48 & 0.630 & 0.005 \\
\midrule
\multicolumn{9}{@{}l}{\emph{Head bypassed: the hidden state the head reads, binarized (outside the test family)}} \\
ColNomic & 3{,}584 & 7{,}943$^\S$ & 0.626 & bin* & 8 & 993$^\S$ & 0.628 & $-0.002$ \\
ColPali & 2{,}048 & 2{,}062 & 0.487 & bin* & 8 & 258 & 0.491 & $-0.004$ \\
ColModernVBERT & 768 & 767 & 0.455 & bin* & 8 & 96 & 0.462 & $-0.008$ \\
ColSmol & 960 & 949 & 0.482 & bin* & 8 & 119 & 0.479 & 0.004 \\
\midrule
\multicolumn{9}{@{}l}{\emph{Reference: dense bi-encoder, one 4{,}096-d fp16 vector per page (4\,KB at int8)}} \\
Qwen3-VL-Emb.\ 8B & 4{,}096 & 8 & 0.590 & -- & -- & -- & -- & -- \\
\bottomrule
\end{tabular}

\end{table}

\textbf{Final bytes and quality.} In \cref{fig:frontier}, each checkpoint runs from its native to its smallest certified index; the segment's length is its headroom. A certified
index is on the bytes--quality \emph{frontier} of a candidate set if none in that set is both
smaller and better. Post-hoc methods shrink the projected checkpoints, already compressed by their
head, only \storNarrowRatioLo--\storNarrowRatioHi$\times$ further, to
\storNarrowFinalLo--\storNarrowFinalHi\,KB per page; the head-less ones certify the full $8\times$
we tested on them and end at \storWideFinalLo--\storWideFinalHi\,KB. Within the family, only
ColEmbed's binarized index (\storCeBinKB\,KB) of the head-less three is on the frontier, and
Tomoro-8B's bin+8 index (\storTsEightKB\,KB, \parTsHeadNdcg{}) beats even ColNomic's uncompressed one. ColEmbed after PCA-512 and binarization, the PCA baseline of binary hashing~\cite{gong2011itq} (48\,KB, 0.630, $64\times$) is no larger and scores higher than
every certified projected index but ColSmol's, yet certified ($p=0.011$) only within its own
three-test family, not at $0.05/\battN$; PCA-1024 (95\,KB, 0.635, $32\times$) clears both. A dense bi-encoder,
Qwen3-VL-Embedding-8B~\cite{qwen3vlembed}, scores \denseWide{} at 8\,KB per page (fp16; int8, not scored, halves it). That matches or
beats the certified indexes of four projected checkpoints with 6--13$\times$ fewer bytes.

\textbf{The head-bypass trade-off.} A binarized hidden state of width $d$ costs $d/8$ bytes per
token and a 128-dimensional int8 vector 128 bytes, so bypassing the head gives the smaller index
when $d<1{,}024$. We compare each bypassed, binarized index (stars in \cref{fig:frontier}) with the
released checkpoint's native index. ColModernVBERT's takes 75\% of the bytes and scores \headlessCmvbGain{} higher.
ColSmol's takes \headlessCsPct\% of the bytes and scores \headlessCsGain{} higher. ColPali's
scores \headlessCpGain{} higher at twice the bytes. ColNomic's takes about \bypCnByteRatio{} times
the bytes and scores \bypCnBinNdcg{} against \parCnFullNdcg{}.
All four gains are significant in a one-sided
superiority test against the released native index ($p\le2\times10^{-5}$), run outside the test
family.
Compressed in turn, the released checkpoint wins back on size, not on quality (\cref{tab:storage}).

\section{Transfer Across Corpora and Collection Sizes}\label{sec:corpus}

The claim would be refuted here if, on another corpus or in a larger collection, a head-less
checkpoint lost as much to $8\times$ binarization as a projected one.

\textbf{New corpora.} On MMDocIR, head-less checkpoints lose \probeWideMMLo--\probeWideMMHi{}
and the eight projected ones \fillMMLo--\probeNarrowMMHi{}; on slides
the ranges are \probeWideSlLo--\probeWideSlHi{} and \probeNarrowSlLo--\probeNarrowSlHi{}
(\cref{tab:probe}).

\textbf{Predictions on slides.} Before embedding each checkpoint's slides, we
predicted that binarization would be certified under correction for exactly the head-less
checkpoints. Ten of eleven matched; ColEmbed-4B is only nominally certified. The predicted
EigQ-3 certificate for projected checkpoints held on slides for three of eight:
ColNomic, Tomoro-8B and Tomoro-4B.

\textbf{Single recipes transfer less reliably.} Ten recipes certified on ViDoRe, at least nominally,
hold no certificate on MMDocIR; apart from pooling, every ViDoRe certificate with a loss below
\bufferB{} survives there and, where run, at 150k pages, at least nominally.

\begin{table}[tb]
\centering
\caption{From 19k to 150k pages the loss to $8\times$ binarization moves by less than 0.003 (ViDoRe
with distractors). Native: nDCG@10 of the native index.}
\label{tab:scale}
\scriptsize\renewcommand{\arraystretch}{0.92}\setlength{\tabcolsep}{5pt}
\begin{tabular}{@{}lcccccc@{}}
\toprule
 & \multicolumn{2}{c}{19k pages} & \multicolumn{2}{c}{40k pages} & \multicolumn{2}{c}{150k pages} \\
\cmidrule(lr){2-3}\cmidrule(lr){4-5}\cmidrule(l){6-7}
Checkpoint & Native & Loss & Native & Loss & Native & Loss \\
\midrule
ColEmbed (head-less) & 0.635 & $-$0.0008 & 0.629 & $-$0.0024 & 0.628 & $-$0.0001 \\
ColNomic (projected) & 0.611 & 0.0114 & 0.608 & 0.0111 & 0.602 & 0.0122 \\
ColQwen (projected) & 0.591 & 0.0193 & 0.586 & 0.0188 & 0.581 & 0.0199 \\
\bottomrule
\end{tabular}
\end{table}

\textbf{Collection size.} On ViDoRe we add distractors (MMDocIR, then GovDocs1~\cite{garfinkel2009govdocs}) up to 150k pages for ColEmbed, ColNomic
and ColQwen and 40k for NemoRet and ColEmbed-4B. From 19k to 150k pages, binarization loss changes by less than
0.003 (\cref{tab:scale}). No recipe tested at every
size its checkpoint reached changes its corrected verdict; one nominal certificate (ColNomic's
EigQ-1) lapses at 150k, still inside the margin. On the nested series of
\cref{sec:setup}, a one-sided 95\% bound on the mean per-query slope of $d_q$ over $\log_2$ size caps
growth over the tested range at \driftCeil{} points (worst of eleven recipes over three checkpoints).

On two further corpora and at every collection size we ran up to 150k pages (there: ColEmbed, ColNomic, ColQwen), every head-less
checkpoint loses less to binarization in point estimate than any projected one.
\section{Discussion and Conclusion}\label{sec:production}

\textbf{For the practitioner.} The published weights show whether there is a head (\cref{tab:models}).
\begin{enumerate}
\item If the checkpoint is head-less, binarize its index to an eighth of the native bytes. This is
certified under correction for seven of our nine checkpoint--corpus pairs (five under clustered flips, a sixth unresolved) and nominally for the
other two (\cref{tab:probe} and its notes). On ColEmbed, PCA-1024 before binarizing reached
$32\times$ (\cref{sec:practical}; one checkpoint, one corpus).
\item If the checkpoint is projected, expect less: the largest ratio we certified under
correction lies between \storNarrowRatioLo$\times$ and \storNarrowRatioHi$\times$ (ViDoRe). Re-embedding
without the head and binarizing is worth a trial (\cref{sec:practical}).
\item Certify the choice on the target corpus, and again after a corpus change or growth
beyond the eightfold we tested; not every certificate transferred (\cref{sec:corpus}).
\end{enumerate}

\textbf{For the provider.} A head is a compression decision made for the user. Uncompressed, the
four bypassed indexes reach \preCnQual--\preQualHi\% of the nDCG@10 of the released
checkpoints, at 6--28$\times$ the bytes (\cref{tab:storage}). Release the hidden state the
head reads too, and report bytes per page next to quality.

\textbf{A hypothesis.} Why a head costs more at a fixed width remains unexplained (\cref{tab:bottleneck}). Negative bypassed losses (\cref{sec:checkpoint}) may arise because a sign code removes
the weight of the few very large dimensions that transformer hidden states
carry~\cite{sun2024massive,timkey2021rogue}. The sign-code hypothesis is untested, and a spectral
descriptor did not separate head-less from projected checkpoints.

\textbf{Limitations.} The three head-less checkpoints are all NVIDIA's; the four bypassed ones
are not. We ran the bypass only on ViDoRe at 19k pages. We never retrain, so we compare heads as released, not learned
projections in general; none of the four heads we bypassed is fully trained (\cref{sec:setup}),
and removing Tomoro's two fully trained heads is untested.
 We claim nothing beyond 150k pages or exhaustive scoring~\cite{dhulipala2024muvera,dessert2023,lemur2026}, for text encoders (ColBERTv2~\cite{santhanam2022colbertv2} loses
\cbBinLo{}--\cbBinHi{} to binarization on 19k--150k Natural Questions passages~\cite{kwiatkowski2019nq},
outside the test family) or for models trained for binary codes (Mixedbread's 128-d Wholembed~v3 loses 0.0061 nDCG@10,
0.61 points on its 0--100 scale, inside our margin, on an internal suite without a test~\cite{mxbai2026asym}).

\textbf{Conclusion.} A projection head uses up compression headroom before the index is
built; the weights show whether a checkpoint has one, and the recipe still needs a certificate
on the target corpus.
\bibliographystyle{splncs04}
\bibliography{refs}

\ifsupp
\appendix
\setcounter{table}{0}
\renewcommand{\thetable}{A\arabic{table}}
\section{Encoder Details}\label{app:models}

\begin{table}[h]
\caption{The wide form of \cref{tab:models}: every column of that table, plus the exact published
checkpoint and the backbone fan-in each head reduces. \emph{Stored}: \emph{backbone} = the
checkpoint stores its backbone's last hidden states, $\ell_2$-normalized; \emph{projection} = a
head maps them to the stored width. Red.\ is the head reduction, fan-in divided by $d$, so it is $1\times$ exactly
when fan-in is $d$. The index is cached int8, so a token costs $d$ bytes. Usable width and KB per page appear
only in this table; the columns it shares with \cref{tab:models} agree cell for cell.}
\label{tab:models-full}
\centering
\tiny\renewcommand{\arraystretch}{0.92}
\setlength{\tabcolsep}{1.5pt}
\begin{tabular}{@{}lllr@{\hspace{5pt}}rrrrl@{}}
\toprule
 & & Stored & Fan- & & KB/ & & Usable & \\
Encoder & Checkpoint & repr. & in & $d$ & page & Red. & width & License \\
\midrule
ColEmbed (8B) & {\tiny\texttt{nemotron-colembed-vl-8b-v2}} & backbone & 4{,}096 & 4{,}096 & 3{,}050 & $1\times$ & 40.1\% & CC-BY-NC \\
NemoRet (4B) & {\tiny\texttt{llama-nemoretriever-colembed-3b-v1}} & backbone & 3{,}072 & 3{,}072 & 5{,}406 & $1\times$ & 38.7\% & NVIDIA NC \\
ColEmbed-4B (4B) & {\tiny\texttt{nemotron-colembed-vl-4b-v2}} & backbone & 2{,}560 & 2{,}560 & 1{,}907 & $1\times$ & 33.6\% & CC-BY-NC \\
Tomoro-8B (8B) & {\tiny\texttt{TomoroAI/tomoro-colqwen3-embed-8b}} & projection & 4{,}096 & 320 & 391 & $12.8\times$ & 67.1\% & Apache-2.0 \\
Tomoro-4B (4B) & {\tiny\texttt{TomoroAI/tomoro-colqwen3-embed-4b}} & projection & 2{,}560 & 320 & 391 & $8\times$ & 64.6\% & Apache-2.0 \\
ColNomic (7B) & {\tiny\texttt{colnomic-embed-multimodal-7b}} & projection & 3{,}584 & 128 & 284 & $28\times$ & 80.3\% & Apache-2.0 \\
ColNomic-3B (3B) & {\tiny\texttt{colnomic-embed-multimodal-3b}} & projection & 2{,}048 & 128 & 284 & $16\times$ & 78.0\% & Apache-2.0 \\
ColQwen (3B) & {\tiny\texttt{vidore/colqwen2.5-v0.2}} & projection & 2{,}048 & 128 & 284 & $16\times$ & 75.6\% & non-comm. \\
ColPali (3B) & {\tiny\texttt{vidore/colpali-v1.3}} & projection & 2{,}048 & 128 & 129 & $16\times$ & 69.3\% & Gemma \\
ColModernVBERT (250M) & {\tiny\texttt{ModernVBERT/colmodernvbert}} & projection & 768 & 128 & 128 & $6\times$ & 55.9\% & MIT \\
ColSmol (500M) & {\tiny\texttt{vidore/colSmol-500M}} & projection & 960 & 128 & 127 & $7.5\times$ & 60.6\% & MIT \\
\midrule
\multicolumn{2}{@{}l}{\emph{ColEmbed prefix-truncated} (d128)} & prefix & 4{,}096 & 128 & 95 & -- & 78.7\% & \\
\bottomrule
\end{tabular}

\end{table}

\section{Compression Methods}\label{app:methods}

This appendix supports the one-sentence method descriptions of \cref{sec:setup}. It says how each
method is fitted, what it costs in bytes, and how methods compose.

\textbf{PCA.}
We fit PCA-$k$ \emph{uncentered}, on the eigenvectors of
$N^{-1}\sum_j\mathbf{d}_j\mathbf{d}_j^{\top}$, and write $\lambda_i$ for the eigenvalues. Patch
vectors share a large mean component, and centering removes it.
Centering costs up to ten nDCG points.

\textbf{What is fitted, and on what.}
PCA and PQ are fitted on 150{,}000 token vectors from the scored corpus. The eigenbasis and the
ResQ codebooks are fitted on 200 of its pages. No fit uses queries or relevance judgments. We also
fitted on a corpus other than the scored one. A PCA basis fitted on another corpus moves losses by
at most 0.0062. Codebooks and EigQ scales fitted on another corpus move losses by up to 0.03.

\textbf{EigQ.}
In the notation of \cref{eq:eigq}, EigQ-$b$ rotates each token into the uncentered eigenbasis
and divides coordinate $i$ by its scale $\sqrt{\lambda_i}$. It then stores $b$ bits per coordinate
on the Lloyd--Max grid. Decoding reverses the scaling and the rotation and re-normalizes the vector. A vector
costs $bd/8$ bytes, against the $d$ bytes of the native index. EigQ-1 therefore matches
binarization at $8\times$. EigQ-2 gives $4\times$ and EigQ-3 gives $8/3\approx2.7\times$.

\textbf{ResQ.}
ResQ-$b$ is a standalone method. Each vector
is assigned to one of $K$ coarse centroids, fitted on the same 200 pages. We store the centroid's
index and the vector's residual from the centroid at $b$ bits per coordinate. We use the centroid
only to decode the vector, not to generate candidates. With $K=1024$ a vector costs
${\lceil\log_2 K\rceil/8 + bd/8}$ bytes. At $d=128$ this makes ResQ-2 a $\resqRatio\times$ recipe
and ResQ-1 a $\resqOneRatio\times$ recipe. At $d=4{,}096$ the two ratios are $4\times$ and
$8\times$.

\textbf{Composition and byte accounting.}
Methods compose in the order project, pool, quantize. PQ tokens are re-normalized after decoding,
because MaxSim scores are dot products and inflated norms would win. The byte counts of the native
index omit the fp16 scale that int8 stores per token, which understates every compression ratio.
The byte counts of PQ and bin+$h$ include their scales.

\section{Test Family, Controls and the Pilot}\label{app:tests}

This appendix supports the certificate and the test family of \cref{sec:setup}. It gives the
mechanics of the test, the sensitivity check with clustered flips, the controls for EigQ and the
design of the pilot.

\textbf{The sign-flip test.}
Exact randomization validity at the null boundary requires the joint distribution
of the shifted losses $d_q-\delta$ to be invariant under the allowed sign flips
~\cite{ernst2004permutation,good2005permutation}; this condition is not guaranteed here.
We therefore assess robustness through empirical calibration and two alternative
tests. A paired one-sided $t$-test and a studentized bootstrap-$t$ reproduce every
nominal and Bonferroni-corrected decision across all \battN{} tests.
The calibration results and full test comparison are in the statistical supplement
that ships with the artifact.

\textbf{$p$-values.}
Each $p$-value is $(\text{hits}+1)/(B+1)$ with $B=\battNperm{}$ sign flips, so no $p$-value falls
below about $10^{-5}$. Cells near the
Bonferroni level are re-run with $10^7$ flips, by a rule filed on the day of the re-runs. Ties between duplicate
pages are broken by document id. The artifact dates each test that was added to the test family.

\textbf{Clustered flips.}
We flip one sign per slide deck or source document, in place of one per query. Of the
\cluCorrN{} certificates under correction, \cluKept{} keep their certificate, \cluLost{} lose it
and one, ColPali's EigQ-2 on MMDocIR, is gained ($p=1.4\times10^{-4}$, at the level itself). Each of the \cluLost{} is then above the Bonferroni level $0.05/\battN{}$ and
only nominally certified. Three are on MMDocIR: ColEmbed's binarization ($p=1.7\times10^{-4}$),
ColQwen's EigQ-3 ($2.4\times10^{-4}$) and NemoRet's EigQ-2 ($2.2\times10^{-4}$). Two are on ViDoRe
at 19k pages: ColModernVBERT's EigQ-3 ($3.0\times10^{-4}$) and ColNomic's ResQ-2
($1.4\times10^{-3}$). Three are on the slide corpus: ColEmbed-4B's pool-25 ($1.9\times10^{-4}$),
ColNomic's pool-50 ($1.5\times10^{-4}$) and Tomoro-4B's EigQ-3 ($1.7\times10^{-4}$). For this
reason \cref{tab:probe} prints each adjusted bound beside its verdict. A second sensitivity analysis groups linked documents into connected components;
it yields 73 certificates under correction, compared with 79 for the
document/deck grouping and \cluCorrN{} under independent per-query flips.
A few Monte-Carlo decisions remain unresolved near the Bonferroni level, but all
three head-less ViDoRe binarization certificates at 19k survive both grouping
schemes.

\textbf{Nominal certificates of ColEmbed-4B.}
The binarization of ColEmbed-4B is nominally certified on the slide corpus, with $p=1.9\times10^{-4}$ at
$10^7$ flips. It is nominally certified on MMDocIR as well, with $p=2.3\times10^{-4}$.

\textbf{Controls for EigQ.}
We ran three controls for EigQ. The first replaces the eigenbasis by a random rotation. The second
drops the rotation. The third spends the same bytes on the signs of twice as many random
projections. Their results are in the artifact.

\textbf{The pilot.}
The pilot isolates collection size. Its 92 queries and their relevant pages stay fixed while we
add \emph{distractors}, unjudged pages presumed irrelevant, as in
CoRECT~\cite{caspari2026corect}. It has seven collection sizes, from 500 to 150k pages. With 92
queries the pilot cannot certify anything, because its median minimum detectable effect is 2.6
nDCG points. The conventional two-sided test quoted in \cref{sec:setup} is Holm-corrected within
each point of the pilot. The pilot has three further limits. Past 40k pages it covers only
ColNomic. Its distractors switch to MMDocIR and government
documents~\cite{garfinkel2009govdocs} as the collection grows. It uses English queries; on
ViDoRe's translated queries, ColNomic's EigQ-3 loss stays below \langWorst{}.

\fi

\end{document}